\documentclass[aps,prb,twocolumn,amsmath,amssymb,superscriptaddress,showpacs,10pt,floatfix]{revtex4-2}

\usepackage[utf8]{inputenc}
\usepackage{fontenc}

\usepackage{amsfonts}
\usepackage{amsthm}
\usepackage{mathtools}

\usepackage{graphicx}
\usepackage[table]{xcolor}
\usepackage{textcomp}
\usepackage{epstopdf}
\usepackage{braket}

\usepackage{dcolumn}
\usepackage{multirow}
\usepackage{soul}
\usepackage{comment}
\usepackage{booktabs}

\usepackage[
    colorlinks=true,
    linkcolor=blue,
    urlcolor=blue,
    citecolor=blue,
    filecolor=blue,
    bookmarksopen=true,
    pdfauthor={DZ-JPRA-PAO},
    pdftitle={MBS-BIC-MQDS},
    pdfsubject={MBS-BIC-MQDS-Manuscript},
    pdfpagemode=UseOutlines
]{hyperref}

\begin{document}

\title{Topological bound states in the continuum in a non-Hermitian Hamiltonian: A single quantum dot coupled to a topological necklace}
\author{C. Becerra}
\email{clemente.becerra@usm.cl}
\affiliation{Departamento de F\'isica, Universidad T\'ecnica Federico Santa Mar\'ia, Casilla 110-V, Valpara\'iso, Chile.}
\author{D. Zambrano}
\email{dzambranom@utem.cl}
\affiliation{ 
Departamento de Física, Facultad de Ciencias Naturales, Matemática y del Medio Ambiente,
Universidad Tecnológica Metropolitana,
Las Palmeras 3360, Ñuñoa 780-0003, Santiago, Chile.}
\author{J. P. Ramos-Andrade}
\affiliation{Departamento de F\'isica, Universidad de Antofagasta, Av. Angamos 601, Casilla 170, Antofagasta, Chile.}
\author{S. Bravo}
\affiliation{Departamento de F\'isica, Universidad T\'ecnica Federico Santa Mar\'ia, Casilla 110-V, Valpara\'iso, Chile.}
\author{P. A. Orellana}
\affiliation{Departamento de F\'isica, Universidad T\'ecnica Federico Santa Mar\'ia, Casilla 110-V, Valpara\'iso, Chile.}
\date{\today}
\begin{abstract}

In this article, we investigate the electronic transport through a quantum dot coupled to normal leads and a topological loop, modeled as a Su-Schrieffer-Heeger (SSH) chain. The Green's function formalism is employed to analyze the transmission probability and density of states, revealing that this system supports two distinct types of bound states in the continuum (BICs). The results indicate that the eigenstates of the isolated SSH chain can become BICs under specific conditions. For symmetric couplings, the BIC state must be antisymmetric under parity, since the perturbation is parity-symmetric and selection rules prevent coupling. In contrast, for asymmetric couplings, a novel BIC emerges at zero energy, localized at the edges of the chain and exhibiting exponential decay into the bulk. This state is identified as a topological BIC (TBIC), as a chiral sub-symmetry inherited from the SSH chain remains preserved in the global system.

\end{abstract}

\maketitle

\section{Introduction}

In 1929, von Neumann and Wigner introduced a quantum system with a three-dimensional oscillatory potential to obtain a zero-energy solution \cite{vonneumannWigner1929}. They found that the corresponding state was localized near the center of the system, despite its energy residing within a continuous spectrum. This finding challenged conventional concepts of confinement. These states were later termed bound states in the continuum (BICs) \cite{Hsu2016}. Subsequent research has demonstrated that BICs represent a general wave phenomenon observed in acoustic, water, and electromagnetic systems \cite{Lyapina2015, Huang2020, Huang2021, McIver1996, Linton2007, Martinica2008, Bulgakov2008}. BICs form through destructive interference, which suppresses radiative loss rates. Consequently, BICs can be regarded as zero-width resonances with infinite lifetimes. These states have attracted significant interest across multiple research fields due to their counterintuitive properties and diverse potential applications, including robust energy confinement \cite{koshelevAsymmetricMetasurfacesHighQ2018}, radiation control \cite{Rivera2016}, and the development of ultrasensitive detection devices on photonic platforms \cite{Liu2023,bios12121120}.

Recent research has focused on identifying the conditions that enable bound states in the continuum (BICs) to exist in various systems. One mechanism involves symmetry-protected BICs \cite{symmetry_BICs}, where a bound state of one symmetry class embedded in the continuum of another disjoint class is forbidden by selection rules. The stability of these BICs depends on preserving their symmetry. If small internal or external perturbations arise, these states acquire a projection onto the continuum spectrum, hybridize with it, and consequently lose their infinite lifetime.

As a result, the study of topological systems has become increasingly important due to their robustness against perturbations and defects \cite{Hasan2010, Qi2010}, enabling the creation of states that combine the localization of a BIC with the protection of a topological edge state. These states are known as topological BICs (TBICs) \cite{Zhen2014, Benalcazar2020, Cerjan2020,Yin2025}. In this context, one-dimensional tight-binding atomic chains serve as effective models for studying BICs, as they clearly illustrate interference and confinement phenomena \cite{Rafa.PhysRevB.90.035434, Pinto2024}. The Su-Schrieffer-Heeger (SSH) model, in particular, is a prototypical example: a minimal modulation of the couplings leads to distinct topological phases \cite{Su1979, Batra2020, MondalSSHFundamentals2025,Asboth_2016}, making it the simplest model for generating TBICs \cite{TBICsD}.

In this article, we introduce a method for forming both BICs and TBICs, protected by parity and chiral symmetry, respectively, within a model consisting of a single-level quantum dot (QD) embedded between current leads. These are also connected to a topological chain modeled as an SSH chain. The latter is attached to the QD at both ends, creating a loop within the system.

This paper is organized as follows. In Sec. \ref{Model}, we introduce the model, the corresponding Hamiltonian, and the method used. In Sec. \ref{Results}, we present the results and discussion. Concluding remarks are provided in the final section.

\section{The Model}\label{Model}

\begin{figure}[t]
    \centering
    \includegraphics[width=1.0\linewidth]{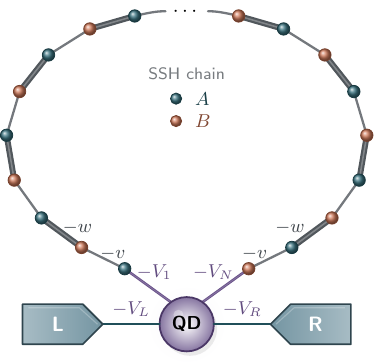}
    \caption{Schematic representation of the system: a ring-shaped system consisting of an SSH chain coupled at both ends to a QD. The left and right contacts are modeled as semi-infinite one-dimensional chains connected to the QD at their ends}. 
    \label{modelo}
\end{figure}

We consider a system formed by a single QD, two normal leads, and a topological nanowire (TNW). The QD
is connected to both leads, labeled as L and R. It is also coupled to both ends of the TNW, as shown schematically in FIG.~\ref{modelo}. We model the system using a tight-binding Hamiltonian in the form:
\begin{equation}
    H = H_{\text{leads}} + H_\text{dot} + H_\text{dot-leads} + H_\text{TNW} + H_\text{dot-T}\,,
    \label{Hamiltonian}
\end{equation}	
where the first three terms on the right hand side correspond respectively to the normal leads, the QD, and
the connection between them. These are given by
\begin{eqnarray}
    H_{\text{leads}} &=& \sum_{\alpha,{\bf k}}{ \varepsilon_{\alpha, {\bf k}} c_{\alpha, {\bf k}}^\dagger c_{\alpha, {\bf k}} }\,\text{,} \\
    & & \nonumber \\ 
    H_\text{dot} &=& \varepsilon_{d} d^\dagger d\,\text{,} \\
    & & \nonumber \\ 
    H_\text{dot-leads} &=& \sum_{\alpha,{\bf k}}{t_{\alpha} d^\dagger c_{\alpha, {\bf k}} } + \text{h.c.} \,\text{,}
\end{eqnarray}
where $c_{\alpha, {\bf k}}^\dagger ( c_{\alpha, {\bf k}} )$ is the electron creation (annihilation) operator with momentum {\bf k} and energy $\varepsilon_{\alpha, {\bf k}}$ in the lead $\alpha = \text{L,R}$. In addition, $d^\dagger (d)$ is the electron creation (annihilation) operator in the QD, with a single energy level $\varepsilon_{d}$. The coupling $t_{\alpha}$ is the
k-independent QD-lead tunneling coupling.\\

The last two terms on the right side of Eq.~\eqref{Hamiltonian} describe the TNW and its connection to the QD. They
are given by
\begin{eqnarray}
    H_\text{TNW} = &-& v\sum_{\ell=1}^N     (a_\ell^\dagger b_\ell     + \text{h.c.})\nonumber\\
                   &-& w\sum_{\ell=1}^{N-1} (b_\ell^\dagger a_{\ell+1} + \text{h.c.}) \,,\label{HTNW} \\
    & & \nonumber \\ 
    H_\text{dot-T} = &-& V_1\left(d^\dagger a_1 + \text{h.c.}\right)\nonumber\\
                     &-& V_N\left(d^\dagger b_N + \text{h.c.}\right)\label{HDOT-T}\,. 
\end{eqnarray}

Here, $a_{\ell}$ ($b_{\ell}$) corresponds to the annihilation operator of the SSH chain in cell $\ell$ and sub-lattice $A$ ($B$), and $v$ is the intra-cell hopping in the chain. At the same time, $w$ is the inter-cell hopping, and finally $V_{1(N)}$ is the coupling parameter between the first (last) site of the chain and the QD. Without loss of generality, we assume that all site energies are the same and set them to zero.

The total Hamiltonian, including the leads, is Hermitian. The leads serve as reservoirs with a continuous spectrum, and their coupling to the QD introduces a self-energy $\Sigma_\alpha(\varepsilon)$ in the QD's Green's function. In the wide-band limit, this self-energy becomes purely imaginary and energy-independent: $\Sigma_\alpha = -i\Gamma_\alpha$ (see Appendix \ref{apendiceA}), where $\Gamma_\alpha$ characterizes the escape rate from the QD into lead $\alpha$. Absorbing this self-energy into an effective non-Hermitian term $-i\Gamma$ (with $\Gamma = \Gamma_L + \Gamma_R$) eliminates the leads' degrees of freedom and yields a reduced Hamiltonian that describes the QD--SSH subsystem with an effective loss rate. This method captures the open nature of the system while preserving the essential physics of the bound states. The modified Hamiltonian is then given by:
\begin{equation}
    \tilde{H}=  H_\text{ed}  + H_\text{TNW} + H_\text{dot-T}\,,\label{H}
\end{equation}	
where the last two terms are identical to those as Eqs.~\eqref{HTNW} and \eqref{HDOT-T}, while the first term becomes:

\begin{equation}
    H_{\text{ed}}=-i\Gamma d^{\dagger}d\,,
\end{equation}
where $\Gamma$ represents the leakage rate. In this scenario, we consider the system as a coupling between two subsystems, in which the Hamiltonian takes the following matrix form:
\begin{equation}
     \tilde{H}=\begin{pmatrix}
        H_{\text{ed}}              && H_{\text{dot-T}} \\ \\
        H^{\dagger}_{\text{dot-T}} && H_{\text{TNW}}
    \end{pmatrix}\,.
\end{equation}

In $\tilde{H}$, the QD constitutes the unique radiative channel connecting the SSH chain to the continuum. As a result, all decay processes are mediated exclusively through the QD. Therefore, a state with zero projection onto the QD remains completely decoupled from the continuum.\\
To calculate the spectrum, we employ the standard Green's function formalism. This approach allows us to numerically investigate the system's transport properties by inverting the expression relating the retarded Green function to the properties of semi-infinite chains. The retarded Green's function is defined as:
\begin{equation}
    G^{r}(\varepsilon) = ( (\varepsilon+i\eta)\mathbf{I}-H )^{-1}\,,
    \label{definicion funcion de green}
\end{equation}
where $\varepsilon$ is the energy, $\mathbf{I}$ is the identity matrix, and $\eta$ is an infinitesimal positive number. Then, we can obtain the system's density of states:
\begin{equation}
    \text{DOS}(\varepsilon)= -\frac{1}{\pi}\text{Im}[\text{Tr }G^r(\varepsilon)]\,. 
    \label{DOS}
\end{equation}
Since the QD is the only radiating channel in the system, we can calculate the transmission coefficient using the Landauer-Büttiker formalism by evaluating its Green's function matrix element:
\begin{equation}
    T(\varepsilon) = \Gamma^2|G_{DD}|^2\,.
    \label{transmision}
\end{equation}

\section{Results}\label{Results}

In what follows, all results are presented in units of the energy scale $\Gamma$, which is used throughout the manuscript, and at a temperature $\mathcal{T}=0$. Furthermore, the system parameters are fixed as $w=\Gamma$, $v=0.3\Gamma$, and $V_{1(N)}<v$.

\subsection{BICs protected by spatial symmetry}

The parameter $\delta V = |V_1-V_N|$ is defined to distinguish two cases: symmetric coupling between QD and the borders of the SSH chain ($\delta V = 0$), and asymmetric coupling ($\delta V \neq 0$).

Figure \ref{fig2}  display the transmission and density of states (DOS) as functions of energy. The dashed lines indicate the location of the eigenenergies of the isolated TNW composed of five dimers. When $\delta V=0$, the resonances observed in the DOS align with these eigenvalues. We note that some resonances are absent in the transmission spectrum because they correspond to zero-width resonances, as discussed in the Introduction. These states are identified as BICs, with energies that match the antisymmetric states of the SSH chain, calculated numerically in Table \ref{tab:eig_chain_edges}. The remaining states give rise to a Fano resonance in the transmission, arising from interference between continuous and discrete pathways due to coupling between the leads and the loops. This resonance exhibits a delta-like width, indicating a long but finite lifetime, and is referred to as a quasi-BIC. When the coupling symmetry is broken, the previously localized BICs become quasi-BICs. This transformation occurs because the $\delta V$ parameter breaks the spatial symmetry of the system, leading to incomplete destructive interference within the loop compared to the symmetric case.

\begin{table}[ht]
    \centering
    \begin{tabular}{ccccccc}
        \toprule
        $\varepsilon/\Gamma$  &$\,\quad$&  $\langle 0|a_1|\psi_n\rangle$  &$\,\quad$&  $\langle 0|b_N|\psi_n\rangle$        &$\,\quad$&  \textbf{BIC?} \\
        \midrule
        $-1.270$  & &  $+6.08\times10^{-2}$  & &  $+6.08\times10^{-2}$  & &  $\times$     \\
        $-1.149$  & &  $+1.12\times10^{-1}$  & &  $-1.12\times10^{-1}$  & &  $\checkmark$ \\
        $-0.971$  & &  $+1.39\times10^{-1}$  & &  $+1.39\times10^{-1}$  & &  $\times$     \\
        $-0.782$  & &  $-1.15\times10^{-1}$  & &  $+1.15\times10^{-1}$  & &  $\checkmark$ \\
        $-0.003$  & &  $-6.72\times10^{-1}$  & &  $-6.72\times10^{-1}$  & &  $\times$     \\
        $+0.003$  & &  $+6.72\times10^{-1}$  & &  $-6.72\times10^{-1}$  & &  $\checkmark$ \\
        $+0.782$  & &  $-1.15\times10^{-1}$  & &  $-1.15\times10^{-1}$  & &  $\times$     \\
        $+0.971$  & &  $+1.39\times10^{-1}$  & &  $-1.39\times10^{-1}$  & &  $\checkmark$ \\
        $+1.149$  & &  $+1.12\times10^{-1}$  & &  $+1.12\times10^{-1}$  & &  $\times$     \\
        $+1.270$  & &  $-6.08\times10^{-2}$  & &  $+6.08\times10^{-2}$  & &  $\checkmark$ \\
        \bottomrule
    \end{tabular}
    \caption{Eigenvalues and edge-site amplitudes of the eigenstates calculated numerically. It is illustrated that the antisymmetric states under parity can become BICs in the symmetric case.}
\label{tab:eig_chain_edges}
\end{table}

The relevant symmetries of the SSH chain are then considered, including parity symmetry, which is described by the unitary operator $P$. Since $H_{\text{TNW}}$ commutes with $P$, the eigenstates of the chain $\ket{\psi_m}$ possess a well-defined parity $\sigma_m=\pm 1$, such that $\psi_j=\pm\psi_{N+1-j}$. According to Eq.~\eqref{condition}, in the case of symmetric coupling, the states that satisfy the BIC condition are the antisymmetric states with respect to parity (see Appendix \ref{apendiceB}), which translates into:
\begin{equation}\label{definitivo}
    \bra{0}a_1\ket{\psi}=- \bra{0}b_N\ket{\psi}\,.
\end{equation}

This example illustrates the parity selection rule. Since $H_{\text{dot-T}}$ is symmetric under parity, the TNW state cannot couple due to its antisymmetry under $P$. When the coupling symmetry is broken, this condition is no longer satisfied, and BICs cannot emerge.

The BICs can be rigorously identified as states that exhibit complete destructive interference at the QD, leading to a vanishing effective coupling. Such states remain perfectly localized within the chain, even when their energy lies within the continuum. Therefore, the condition for a BIC reduces to
\begin{equation}\label{condition}
    \bra{0}dH_{\text{dot-T}}\ket{\psi}=0\,.
\end{equation}

This equation allows us to analytically identify BICs in the system.

\subsection{Topological bound states in the continuum protected by Sub-symmetry}

\begin{figure*}[t]
    \centering
    \includegraphics[width=0.7\linewidth]{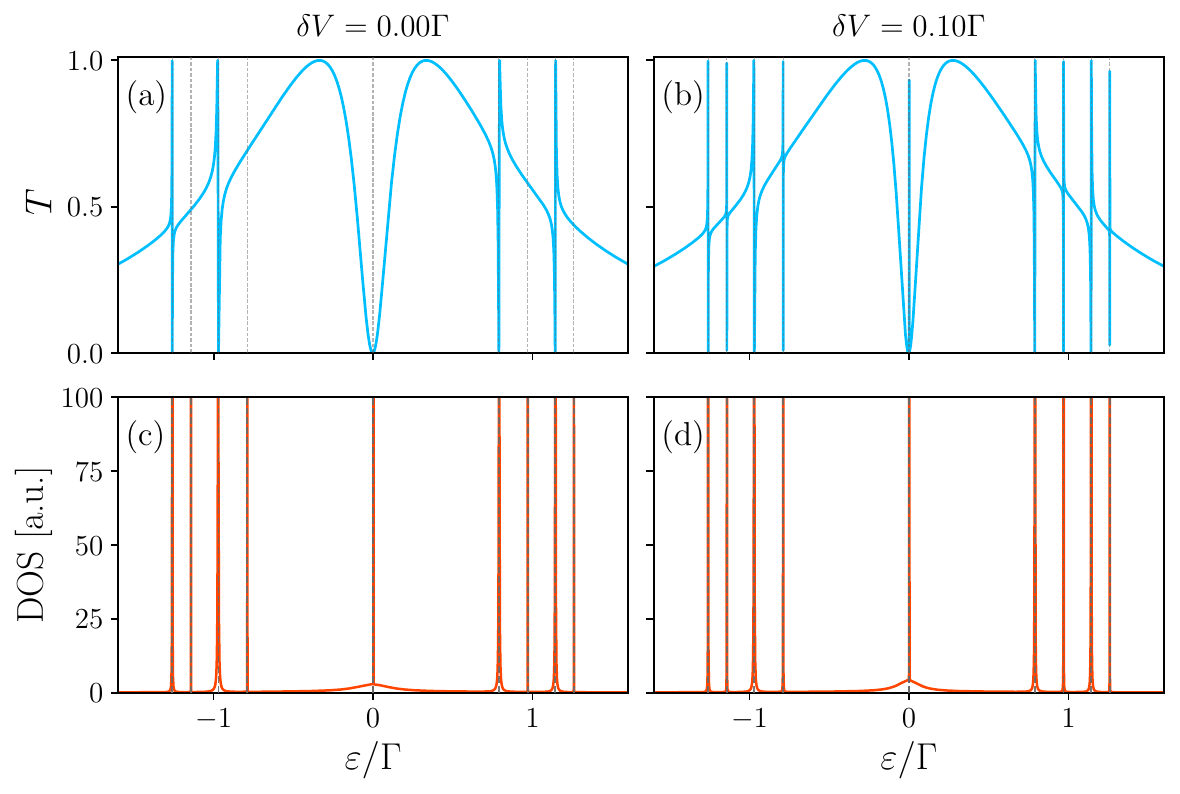}
    \caption{\small Comparison between the symmetric case [\(\delta V = 0\), panels (a) and (c)] and the asymmetric case [\(\delta V \neq 0\), panels (b) and (d)] for a system of 5 dimers in an SSH chain.
Upper panels: transmission \(T\) as a function of the energy.
Lower panels: DOS as a function of energy. 
For the symmetric case, the antisymmetric SSH eigenstates do not appear in the transmission spectrum, forming BICs in the system, while the symmetric states appear as a Fano resonances. When we break the symmetry, the BICs turn into Fano resonances with a very short width, known as quasi-BICs. }
    \label{fig2}
\end{figure*}

\begin{figure}[ht]
    \centering
    \includegraphics[width=0.9\linewidth]{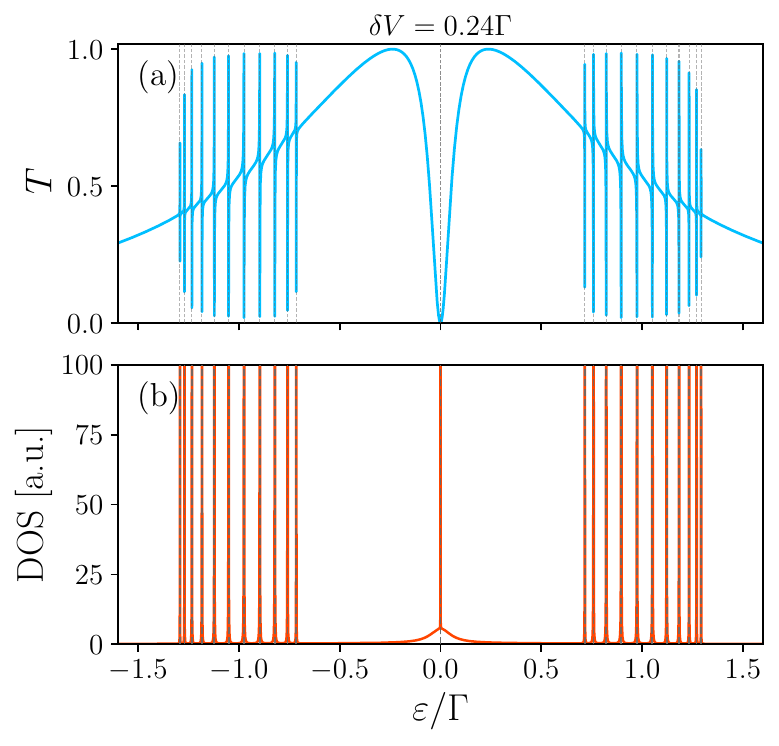}
    \caption{\small Asymmetric case $(\delta V \neq 0)$, for a system of twelve dimers in an SSH chain. (a) Transmission \(T\) as a function of the energy. (b) DOS as a function of energy. The parity symmetry is broken because $\delta V \neq 0$. Even with this condition, the zero-energy state remains a perfectly localized BIC, unlike the other resonance states.}
    \label{12-dimeros}
\end{figure}

This section examines TBICs protected by sub-symmetry. Defining the parameter $r=w/v$ allows analysis of the system in both trivial ($r<1$) and topological ($r>1$) phases. As shown in Fig.~\ref{fig2}, the energy spectrum is symmetric around zero energy, a property inherited from the chiral symmetry of the SSH chain. Accordingly, the separation between positive and negative energies is proportional to $\Delta \varepsilon\propto r^{-N}$. To observe the emergence of the zero-energy state, the number of dimers in the SSH chain must be increased. Using the parameters specified at the beginning of this section, the state owe investigated the state of interest for an SSH chain with twelve dimers, as shown in Fig. \ref{12-dimeros}. Under asymmetric couplings, the DOS reveals a zero-energy state that is absent in the transmission spectrum. This state corresponds to a BIC, which, in contrast to parity-protected BICs, remains robust against disruptions of spatial symmetry in the system.

\begin{figure*}[t]
    \centering
    
    \includegraphics[width=0.75\linewidth]{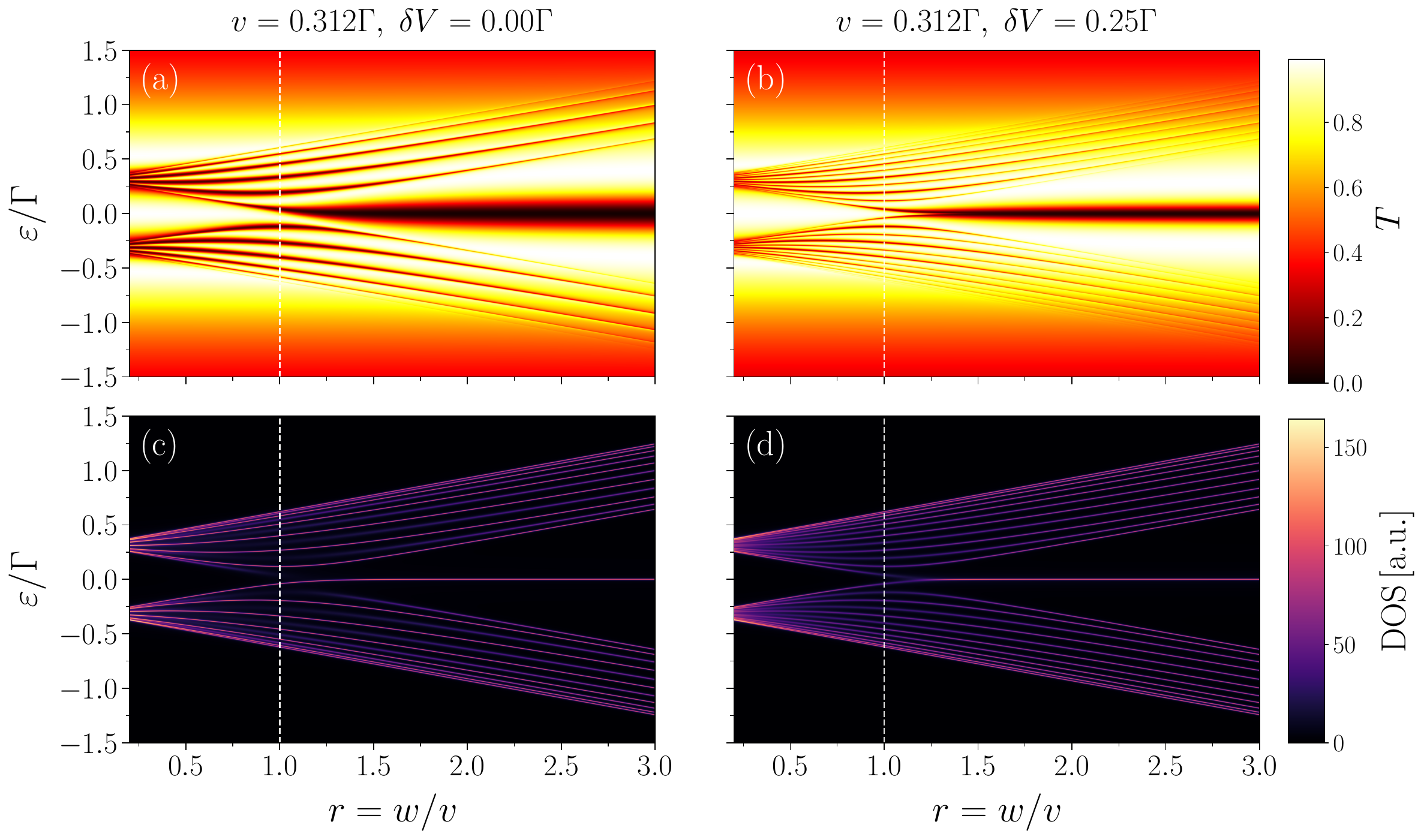}
    \caption{Comparison between the symmetric case [\(\delta V = 0\), panels (a) and (c)] and the asymmetric case [\(\delta V \neq 0\), panels (b) and (d)] for a system of 12 dimers in an SSH chain, across the transition from the trivial phase (\(r < 1\)) to the topological phase (\(r > 1\)). Upper panels: transmission \(T\) as a function of energy. Lower panels: DOS as a function of energy. In both cases, a zero-energy state in the DOS emerges for $r>1$, but does not appear in the transmission spectrum. As a consequence, there exists a BIC that is robust against the broken parity symmetry.}
    
    \label{transition}
\end{figure*}

\begin{figure*}[t]
    \centering
    \includegraphics[width=0.65\linewidth]{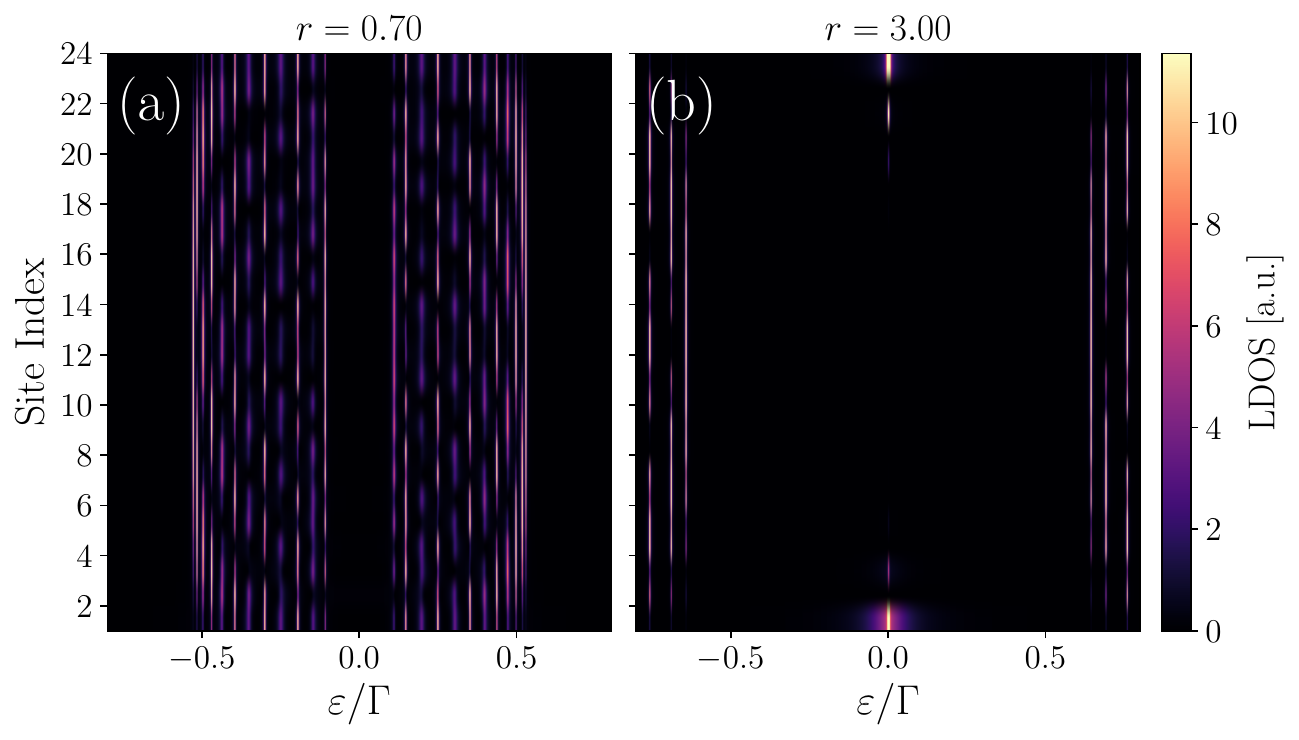}
    
    \caption{\small Local density of states for a twelve-dimer SSH chain in the asymmetric case $\delta V \neq 0$. The left panel shows the chain in the trivial phase, while the right panel shows the chain in the topological phase. In the right panel, a zero-energy state can be observed, located almost entirely on the chain boundaries. This state does not appear in the trivial phase and clearly illustrates the bulk-boundary correspondence. }
    \label{contour-DOS}
\end{figure*}

To further characterize this state, its evolution across the topological phase transition is examined for both symmetric and asymmetric couplings. Figure~\ref{transition} presents the transmission and density of states (DOS) as functions of energy and the ratio $r$ for a topological chain comprising twelve dimers. In both symmetric and asymmetric cases within the trivial phase, the DOS does not exhibit a zero-energy state. During the transition to the topological phase, a zero-energy state emerges that is absent from the transmission spectrum, indicating localization within the chain. This observation demonstrates that the bound state in the continuum (BIC) originates from the topological properties of the chain. Furthermore, Figure~\ref{contour-DOS} shows that for $\delta V\neq 0$, the BIC exists exclusively in the topological phase of the SSH chain and is localized at the edge, decaying exponentially into the bulk. This behavior exemplifies bulk-boundary correspondence. Collectively, these results demonstrate that this state is a BIC protected against parity symmetry breaking. Its robustness is attributed to the persistence of topological edge states, which remain localized at the boundaries and do not couple to the radiating channel.

The analysis of topological states in these systems requires careful consideration. The lack of translational invariance, resulting from the presence of the QD, prevents calculation of a topological invariant in the first Brillouin zone using conventional methods. Multiple strategies have been developed to address this issue in topological systems, including real-space topology \cite{Loring_2015,Cerjan_2022} and the concept of states protected by sub-symmetry (Sub-Sy)\cite{wang2023sub,wang2024construction}. We used the latter method to formalize the characteristics of the state under investigation. The Sub-Sy concept describes a symmetry scenario in which the equation connecting the Hamiltonian and the symmetry operator holds only within a subspace of the total Hilbert space. In the SSH chain, perturbations that break chiral symmetry, such as $A-A$ or $B-B$ couplings, preserve a reduced form of symmetry.
\begin{equation}
    CHC^{-1}P_i=-HP_i\,,\quad i \in\{A,B\}\,,\quad C=P_A-P_B\,.
\end{equation}

In this context, $C$ denotes the chiral operator, and $P_{A(B)}$ represents the projector operator for sublattice $A(B)$. When the system exhibits $A-A$ coupling, the left-edge state is eliminated, whereas the right-edge state persists due to protection by Sub-Sy. Similarly, $B-B$ coupling maintains the left-edge state. Consequently, topological edge states can persist even when global chiral symmetry and quantization of the topological invariant are broken. In this system, while $H_{\text{dot-T}}$ disrupts the global chiral symmetry of the entire ring, this perturbation only couples the chain boundaries to the quantum dot (QD), leaving the intrinsic chiral symmetry of the $H_{\text{TNW}}$ subsystem locally intact. As a result, the coupling rotates the SSH chain basis toward two effective sublattices, $C$ and $D$ (see Appendix \ref{apendiceE}). The QD couples exclusively to sublattice $C$, while subspace $D$ remains completely disconnected from $H_{dot-T}$. This configuration preserves a chiral sub-symmetry within the $D$ sector, protecting the localized zero-energy mode and leading to a TBIC.

Denoting the localized states of the bare SSH chain as ($\ket{u},\ket{b}$) and $\ket{d}$ the QD state, the effective Hamiltonian is written as (see Appendix \ref{apendiceD}) 

\begin{equation}
H_\text{eff} =
    \begin{pmatrix}
        \delta        && 0             && \tilde{t}_{u}\\ \\
        0             && -\delta       && \tilde{t}_{b}\\ \\
        \tilde{t}_{u} && \tilde{t}_{b} && -i\Gamma
    \end{pmatrix},
    \label{modelo efectivo}
\end{equation}
where $\tilde{t}_u$ and $ \tilde{t}_b$ are renormalized
couplings arising from the real-space structure of the edge states. Moreover, $\pm \delta$ are the energies of the topological states ($\ket{u},\ket{b}$). In the topological regime, $\delta \rightarrow 0$. 

\begin{figure*}[t]
    \centering
    \includegraphics[width=1.0\linewidth]{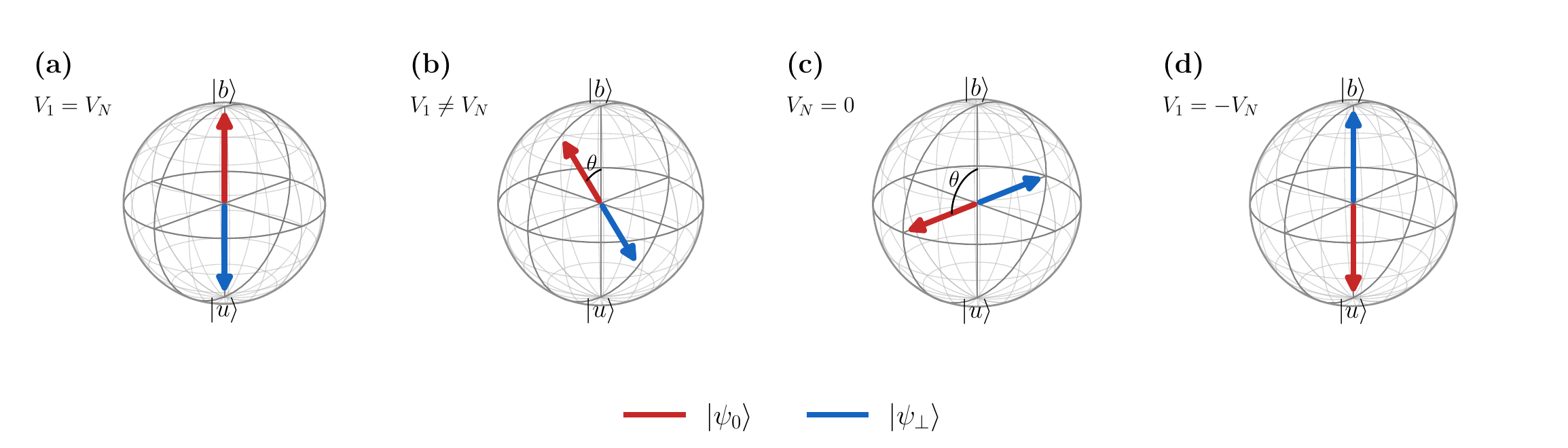}
    
    \caption{\small Schematic representation of $\ket{\psi_0}$ and $\ket{\psi_{{\perp}}}$ in the Bloch sphere for different coupling configurations. Under symmetric coupling (a), the TBIC state $\ket{\psi_0}$ strictly correspond to the $\ket{b}$ edge state, whereas for antisymmetric coupling (d), it aligns with $\ket{u}$. For intermediate asymmetric cases (b-c), $\ket{\psi_0}$ is given by a superposition of both edge states , with the mixing angle $\theta$ depending on the relative magnitudes of $V_1$ and $V_N$. In every case of $\theta$, the vectors representing $\ket{\psi_0}$ and $\ket{\psi_\perp}$ remain antiparallel, illustrating their mutual orthogonality. }
    \label{Bloch-sphere}
\end{figure*}

Applying the following transformation:
\begin{eqnarray}
    U =
    \begin{pmatrix}
        \cos (\theta/2)  && \sin (\theta/2) && 0\\ \\
        -\sin (\theta/2) && \cos (\theta/2) && 0\\ \\
        0                && 0               && 1
    \end{pmatrix}\,,
\end{eqnarray}

with $\cos(\theta/2)=\tilde{t}_{u}/\tilde{t}$, $\sin(\theta/2) = \tilde{t}_{b}/\tilde{t}$, and $\tilde{t} = \sqrt{(\tilde{t}^2_{u}+\tilde{t}^2_{b})}$.
\begin{equation}
    U^{\dagger}H_{\text{eff}}U=\tilde{H}_{\text{eff}} =
    \begin{pmatrix}
        0 && 0         && 0\\ \\
        0 && 0         && \tilde{t}\\ \\
        0 && \tilde{t} && -i\Gamma
    \end{pmatrix}\,.
\end{equation}
The state $\ket{\psi_0(\theta)}=-\sin{(\theta/2)}\ket{u}+\cos{(\theta/2)}\ket{b}$ is readily shown to be the eigenstate of $\tilde{H}_{\text{eff}}$ with zero energy, corresponding to the TBICs (see Appendix \ref{apendiceD}). Defining $\ket{\psi_{\perp}(\theta)}=\cos{(\theta/2})\ket{u}+\sin{(\theta/2)}\ket{b}$, it follows that $\langle{\psi_0}\ket{\psi_{\perp}}=0$. The states $\psi_0$ and $\psi_{\perp}$ are depicted on a Bloch sphere shown in Fig. \ref {Bloch-sphere}. Distinct values of $\theta$ correspond to different couplings $V_1$ and $V_N$. When $V_1=V_N$, $\theta=0$ and $\ket{\psi_0 (0)}=\ket{b}$. For $V_N=0$, $\theta=\pi/2$ and $\ket{\psi_0 (\pi/2)}=\frac{1}{\sqrt{2}}(\ket{u}-\ket{b})$, representing the antisymmetric combination of the $\ket{u}$ and $\ket{b}$ states. If $V_1=-V_N$, then $\theta=\pi$ and $\ket{\psi_{0} (\pi)}=\ket{u}$. 
Therefore, tuning the couplings between the SSH chain and the QD can control the states in the SSH chain, particularly the TBIC. Since we consider only real couplings, the states remain restricted to the meridian plane defined by the azimuthal angle $\phi=0$ on the Bloch sphere. To access the full parameter space and introduce complex couplings,such as those generated by an external magnetic flux, could be incorporated.

Finally, from $H_{\text{eff}}$, it is straightforward to obtain the analytical expression for the behavior of transmission and DOS close to zero energy. The transmission can be written as a superposition of symmetric Fano and Breit-Wigner lineshapes. On the other hand, the DOS can be written as a combination of two Lorentzian line shapes (see Appendix \ref{apendiceC}):

\begin{eqnarray}
    T(\varepsilon) &\approx& \frac{ \varepsilon^2}{\varepsilon^2+\tilde{\Gamma}^2}+\frac{\eta^2}{\varepsilon^2+\eta^2}\bigg(\frac{2\varepsilon}{\tilde{\Gamma}}\bigg)^2 \nonumber\\
    DOS(\varepsilon) &\approx& \frac{1}{\pi}\bigg(\frac{\tilde{\Gamma}}{\varepsilon^2+\tilde{\Gamma^2}}+\frac{\eta}{\varepsilon^2+\eta^2}\bigg).
\label{Te-LDOS}
\end{eqnarray}
where $\tilde{\Gamma}=(\tilde{t}_u^2+\tilde{t}_b^2)/\Gamma$ is the renormalized leakage rate. As $\eta$ approaches zero, the transmission simplifies to a single symmetric Fano line shape, while the DOS becomes the sum of a Lorentzian line shape and a Dirac-$\delta$ function. The Dirac-$\delta$ function represents the TBIC.

\begin{figure*}[t]
    \centering
    \includegraphics[width=0.7\linewidth]{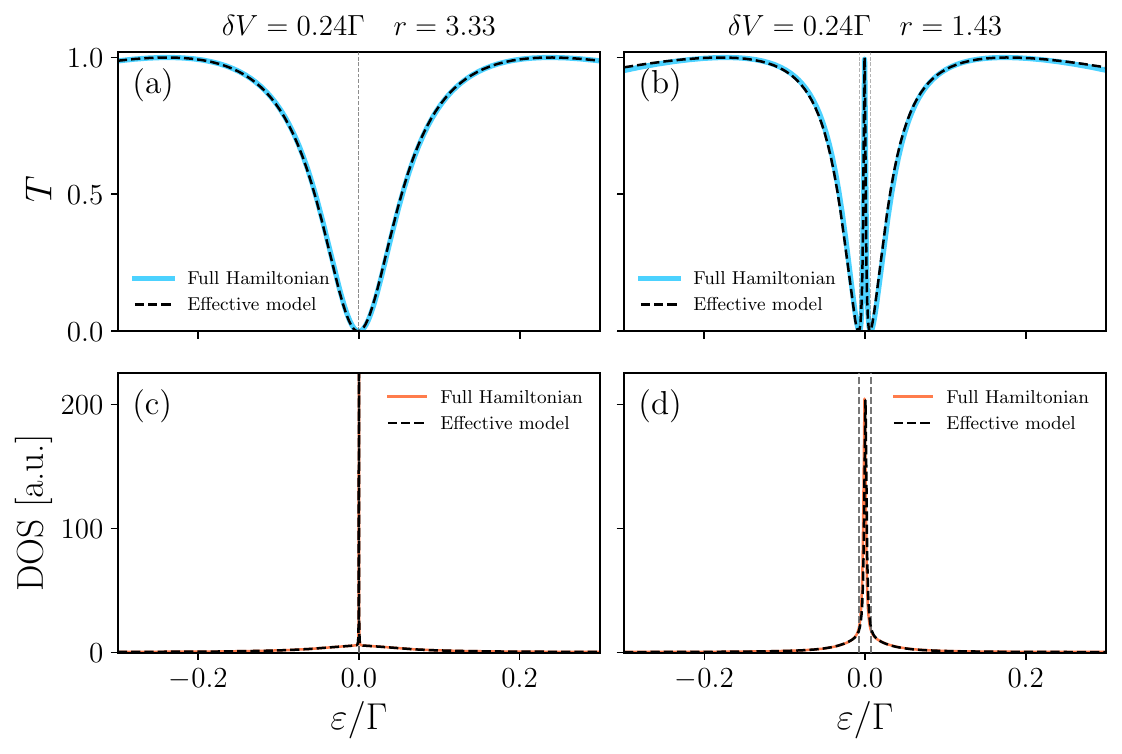}
    \caption{\small 
    Transmission probability and DOS of $H_{\text{eff}}$ as a function of energy for $\delta V =0.24$ and (a-c) $r=3.33$ and (b-d) $r=1.43$. Solid lines indicate the full Hamiltonian numerical result, while dashed lines indicate the fitting with the Fano line shapes and Lorentzian line shapes, respectively.}
    \label{T-LDOS}
\end{figure*}

Figure \ref{T-LDOS} shows the transmission probability and DOS of $H_{\text{eff}}$ as a function of energy for $\delta V =0.24$, with $r=3.33$ in panels (a,c) and $r=1.43$ in panels (b,d) . Solid lines indicate the full Hamiltonian numerical result, and dashed lines indicate the fitting with the Fano line shapes and Lorentzian line shapes, respectively.

\section{Summary}\label{Summary}

We investigated BIC formation using a minimal tight-binding system within the Green's function formalism, calculating transmission and density of states as functions of energy. The analysis demonstrates that the eigenstates $\ket{\psi}$ of the isolated SSH chain can become BICs under specific conditions. For symmetric couplings, $\ket{\psi}$ must be antisymmetric under parity, since the perturbation is symmetric and the selection rules prevent coupling. Furthermore, a zero-energy state $\ket{\psi}$ emerges exclusively in the topological phase ($v<w$) of the SSH chain, located at the edges of the chain. This state constitutes a TBIC because the perturbation preserves a chiral sub-symmetry that protects the corresponding topological edge state. Although the conventional topological invariant is not directly applicable to the full effective system, the state remains protected by this sub-symmetry. Importantly, this state is robust against spatial symmetry breaking induced by asymmetric coupling, which distinguishes it from previously discussed BICs.

\begin{acknowledgments}The authors acknowledge financial support from DGIIP USM PI-LIR-26-10, FONDECYT Grant No.  1230933. J.P.R.-A. is grateful for the financial support of FONDECYT Iniciaci\'on grant No. 11240637.
\end{acknowledgments}

\bibliographystyle{apsrev4-1}
\bibliography{references}

\appendix

\section{Imaginary energy in the QD}\label{apendiceA}

To demonstrate the emergence of a complex effective energy in the QD, we calculate the self-energy introduced by its coupling to the leads. We employ the equation of motion (EOM) procedure for the retarded Green's function:
\begin{equation}
    G_{dd}^r(t,t') = -\frac{i}{\hbar} \theta(t-t') \langle \{ d(t), d^{\dagger}(t') \} \rangle\,.
\end{equation}

Taking the time derivative of the Green's function, and applying the product rule, we get:
\begin{equation}
\begin{split}
    i\hbar \frac{d}{d t}G_{dd}^r(t,t') &= i\hbar \left( -\frac{i}{\hbar}\delta(t-t')\langle \{d(t), d^{\dagger}(t)\} \rangle \right. \\
    &\left. - \frac{i}{\hbar}\theta(t-t') \left\langle \left\{ \frac{d}{d t}d(t), d^{\dagger}(t') \right\} \right\rangle \right)\,.
\end{split}
\end{equation}

The temporal derivative of the operator is evaluated using the Heisenberg equation of motion:
\begin{equation}
    i\hbar \frac{d}{dt}d(t) = [d(t), H]\,.
\end{equation}

We proceed to calculate the commutator of the QD o\-pe\-ra\-tor with the total Hamiltonian. Using the commutator property $[A,BC] = \{A,B\}C - B\{A,C\}$ alongside the canonical fermionic anticommutation relations $\{d,d^{\dagger}\}=1$ and $\{d,c_{\alpha,{\bf k}}\}=0$, we obtain:
\begin{equation}
\begin{split}
    [d(t), H] &= \varepsilon_d [d(t), d^{\dagger}(t)d(t)] \\ 
    &+ \sum_{\alpha,{\bf k}} t_{\alpha,{\bf k}} [d(t), c_{\alpha,{\bf k}}^{\dagger}(t)d(t) + d^{\dagger}(t)c_{\alpha,{\bf k}}(t)]
\end{split}
\end{equation}
\begin{equation}
    [d(t), H] = \varepsilon_d d(t) + \sum_{\alpha,{\bf k}} t_{\alpha,{\bf k}} c_{\alpha,{\bf k}}(t)\,.
\end{equation}

Replacing this result into the EOM, and using $\{d(t), d^{\dagger}(t)\}$ $=1$ for the delta term we obtain:
\begin{equation}
\begin{split}
    i\hbar \frac{d}{d t}G_{dd}^r(t,t') &= \delta(t-t') - \frac{i}{\hbar}\theta(t-t') \bigg( \varepsilon_d \langle \{ d(t), d^{\dagger}(t') \} \rangle  \\
    &+ \sum_{\alpha,{\bf k}} t_{\alpha,{\bf k}} \langle \{ c_{\alpha,{\bf k}}(t), d^{\dagger}(t') \} \rangle \bigg)\,.
\end{split}
\end{equation}

Recognizing the definitions of the Green's functions, this simplifies to:
\begin{equation}
    i\hbar \frac{d}{d t}G_{dd}^r(t,t') = \delta(t-t') + \varepsilon_d G_{dd}^r(t,t') + \sum_{\alpha,{\bf k}} t_{\alpha,{\bf k}} G^r_{\alpha,{\bf k}}(t,t')\,,
\end{equation}
where $G^r_{\alpha,k}(t,t')$ is the mixed Green's function between the leads and the QD, defined as:
\begin{equation}
    G_{\alpha,{\bf k}}^r(t,t') = -\frac{i}{\hbar}\theta(t-t') \langle \{ c_{\alpha,{\bf k}}(t), d^{\dagger}(t') \} \rangle\,.
\end{equation}

To evaluate this mixed Green's function, we apply the EOM again. Since $\{c_{\alpha,k}(t), d^{\dagger}(t)\} = 0$, the delta function term vanishes:
\begin{equation}
    i\hbar \frac{d}{d t}G_{\alpha,{\bf k}}^r(t,t') = -\frac{i}{\hbar}\theta(t-t') \langle \{ [c_{\alpha,{\bf k}}(t), H], d^{\dagger}(t') \} \rangle\,.
\end{equation}

We compute the commutator for the lead operator:
\begin{equation}
    [c_{\alpha,{\bf k}}(t), H] = \varepsilon_{\alpha,{\bf k}} c_{\alpha,{\bf k}}(t) + t_{\alpha,{\bf k}}^* d(t)\,.
\end{equation}

Substituting this back yields the differential equation for the mixed Green's function:
\begin{equation}
    i\hbar \frac{d}{d t}G_{\alpha,{\bf k}}^r(t,t') = \varepsilon_{\alpha,{\bf k}} G_{\alpha,{\bf k}}^r(t,t') + t_{\alpha,{\bf k}}^* G_{dd}^r(t,t')\,.
\end{equation}

To solve this system of coupled differential equations, we perform a Fourier transform to the energy domain $\varepsilon$. The time derivative operator $i\hbar d/dt$ is replaced by $\varepsilon + i\eta$, where $\eta \to 0^+$ is an infinitesimal ensuring causality. The system becomes:
\begin{equation}
    (\varepsilon + i\eta - \varepsilon_d) G_{dd}^r(\varepsilon) = 1 + \sum_{\alpha,{\bf k}} t_{\alpha,{\bf k}} G_{\alpha,{\bf k}}^r(\varepsilon)\,,
\end{equation}
\begin{equation}
    (\varepsilon + i\eta - \varepsilon_{\alpha,{\bf k}}) G_{\alpha,{\bf k}}^r(\varepsilon) = t_{\alpha,{\bf k}}^* G_{dd}^r(\varepsilon)\,.
\end{equation}

Isolating $G_{\alpha,{\bf k}}^r(\varepsilon)$ from the second equation and substituting it into the first, we get:
\begin{equation}
    (\varepsilon - \varepsilon_d) G_{dd}^r(\varepsilon) = 1 + \left( \sum_{\alpha,{\bf k}} \frac{|t_{\alpha,{\bf k}}|^2}{\varepsilon - \varepsilon_{\alpha,{\bf k}} + i\eta} \right) G_{dd}^r(\varepsilon)\,.
\end{equation}

We identify the term in parentheses as retarded self-energy $\Sigma^r(\varepsilon)$, which encapsulates the effect of macroscopic leads on QD:
\begin{equation}
    \Sigma^r(\varepsilon) = \sum_{\alpha,{\bf k}} \frac{|t_{\alpha,{\bf k}}|^2}{\varepsilon - \varepsilon_{\alpha,{\bf k}} + i\eta}\,.
\end{equation}

Applying the wide-band limit (WBL) approximation, we assume the density of states $\rho_\alpha$ of the leads is constant. Using the Sokhotski–Plemelj theorem, the real part of the integral vanishes, and the imaginary part yields a constant decay rate $\Gamma$:
\begin{equation}
    \Sigma^r(\varepsilon) \approx -i \pi \sum_{\alpha} \rho_\alpha |t_\alpha|^2 \equiv -i\Gamma\,.
\end{equation}

Finally, solving for the QD Green's function, we obtain:
\begin{equation*}
    G_{dd}^r(\varepsilon) = \frac{1}{\varepsilon - \varepsilon_d + i\Gamma}\,.
\end{equation*}

This analytical result demonstrates that coupling to the continuous spectrum of the leads introduces an imaginary term to the denominator. This transforms the bare energy $\varepsilon_d$ into a complex effective energy $\tilde{\varepsilon}_d = \varepsilon_d - i\Gamma$, which represents the dissipative nature of the open quantum system.

\medskip

\section{BICs protected by spatial symmetry}\label{apendiceB}

To identify the states that decouple from the radiation channel, we analyze the transition matrix element bet\-ween an eigenstate of the isolated SSH chain, $\ket{\psi}$, and the QD. The coupling Hamiltonian is given by:
\begin{equation}
    H_{\text{dot-T}} = -V_1(d^{\dagger}a_1 + a_1^{\dagger}d) - V_N(d^{\dagger}b_N + b_N^{\dagger}d)\,,
\end{equation}\\
where $V_1$ and $V_N$ are the tunneling amplitudes at the left and right boundaries, respectively. For the symmetric coupling case ($V_1 = V_N = V$), the expression simplifies to:
\begin{equation}
    H_{\text{dot-T}} = -V[d^{\dagger}(a_1 + b_N) + (a_1^{\dagger} + b_N^{\dagger})d]\,.
\end{equation}

The condition for the formation of a BIC requires the transition amplitude to the QD to vanish, which is evaluated as:
\begin{equation}
    \bra{0} d H_{\text{dot-T}} \ket{\psi} = -V \bra{0} d [d^{\dagger}(a_1 + b_N)] \ket{\psi} = 0\,.
\end{equation}

By applying the anticommutation relation $\{d, d^{\dagger}\} = 1$ and considering that the operator acts on the vacuum state, the condition reduces to:
\begin{equation}
    \bra{0}a_1\ket{\psi} + \bra{0}b_N\ket{\psi} = 0\,,
\end{equation}
resulting in the fundamental requirement for the amplitudes at the edges:
\begin{equation}\label{condicion_paridad}
    \bra{0}a_1\ket{\psi} = - \bra{0}b_N\ket{\psi}\,.
\end{equation}

This equation demonstrates that only antisymmetric states under parity symmetry satisfy the decoupling condition. In these cases, interference at the QD is completely destructive, preventing the state from decaying into the continuum and thus forming a BIC. Conversely, symmetric states remain coupled and appear as resonances in the transmission spectrum.

\medskip

\section{Transmission and DOS from effective model}\label{apendiceC}

From the effective model in Eq. (\ref{modelo efectivo}), it is possible to calculate an analytical expression for the DOS and transmission spectrum near $\varepsilon=0$, using Eq. (\ref{definicion funcion de green}). The Green's function matrix takes the form:
\begin{equation}
G =\begin{pmatrix}
    \varepsilon+i\eta-\delta && 0                        && -\tilde{t}_{u} \\
    \\
    0                        &&\varepsilon+i\eta +\delta && -\tilde{t}_{b} \\
    \\
    -\tilde{t}_{u}           && -\tilde{t}_{b}           && \varepsilon +i\Gamma
\end{pmatrix}^{-1}\,.
\end{equation}

Defining $z_u = \varepsilon+i\eta-\delta$, $z_b = \varepsilon+i\eta+\delta$ and $z_d = \varepsilon+i\Gamma$, it is straightforward to see that $G$ takes the explicit form:
\begin{equation}
G = \frac{1}{\det(G^{-1})} 
    \begin{pmatrix}  
        z_b z_d - \tilde{t}_b^2 && \tilde{t}_u \tilde{t}_b && -z_b \tilde{t}_u \\
        \\
        \tilde{t}_u \tilde{t}_b && z_u z_d - \tilde{t}_u^2 && -z_u \tilde{t}_b \\
        \\
        -z_b \tilde{t}_u        && -z_u \tilde{t}_b        && z_u z_b  
    \end{pmatrix}\,,
\end{equation}
where $\det(G^{-1})$ is the determinant of $[(\varepsilon+i\eta)\mathbf{I}-H_{\text{eff}}]$:
\begin{equation}
    \det(G^{-1})=(z_d)(z_b)(z_u)-\tilde{t}_b^2(z_u)-\tilde{t}_u^2(z_b)
\end{equation}

Given this result, we can calculate the DOS of the effective system using Eq. (\ref{DOS}), obtaining the following expression:
\begin{equation}
    \text{DOS}(\varepsilon) = 
    \frac{
        A(\varepsilon)\,I(\varepsilon) - B(\varepsilon)\,R(\varepsilon)
    }{
        \pi\left[ R(\varepsilon)^2 + I(\varepsilon)^2 \right]
    }\,,
    \label{DOS Efectiva}
\end{equation}
where
\begin{subequations}
    \begin{align}
        A(\varepsilon) &= 3\varepsilon^2-\delta^2 -2\Gamma\eta -\tilde{t}_u^2-\tilde{t}_b^2\,, \label{A} \\
        I(\varepsilon) &= 2\eta\varepsilon^2 + \Gamma \left(\varepsilon^2-\delta^2\right) -\eta \left(\tilde{t}_u^2+\tilde{t}_b^2\right)\,, \label{I} \\
        B(\varepsilon) &= 4\eta\varepsilon + 2\Gamma\varepsilon\,, \label{B} \\
        R(\varepsilon) &= \varepsilon \left(\varepsilon^2-\delta^2\right) -2\Gamma\eta\varepsilon -\tilde{t}_u^2(\varepsilon+\delta) -\tilde{t}_b^2(\varepsilon-\delta)\,. \label{R}
    \end{align}
    \label{eq:coeficientes efectivos}
\end{subequations}

On the other hand, using Eq. (\ref{transmision}), we can obtain an expression for the transmission in the effective system. In this case, the QD's matrix element in the effective Hamiltonian is in $H_{33}$, therefore, we get $T(\varepsilon)$ by evaluating the squared modulus of $G_{33}$ in the Green's function matrix:
\begin{equation}
    T(\varepsilon) = \frac{ \left[ (\varepsilon^2-\delta^2)^2+4\eta^2\varepsilon^2 \right]\Gamma^2 }{R(\varepsilon)^2 + I(\varepsilon)^2 }\,.
    \label{transmision efectiva}
\end{equation}

In the topological regime, where $\delta\rightarrow0$, we focus on the transmission and DOS in the neighborhood of the TBIC $\ket{\psi_0}$, whose energies satisfy the relation $\varepsilon\ll \tilde{t}_u^2+\tilde{t}_b^2$, and $\varepsilon=0$ for the TBIC itself. Applying those limits to Eqs. (\ref{DOS Efectiva}) and (\ref{transmision efectiva}), we get:
\begin{equation}
    \text{DOS}(\varepsilon)=\frac{1}{\pi} \left(\frac{\tilde{\Gamma}}{\varepsilon^2+\tilde{\Gamma}^2} + \frac{\eta}{\varepsilon^2+\eta^2}\right)\,,
\end{equation}
and
\begin{equation}
    T(\varepsilon)= \frac{\varepsilon^2}{\varepsilon^2+\tilde{\Gamma}^2} + \frac{1}{\varepsilon^2+\eta^2}\left(\frac{2\eta\varepsilon}{\tilde{\Gamma}}\right)^2\,,
\end{equation}
where $\tilde{\Gamma}$ is the renormalized leakage rate, whose value is:
\begin{equation}
    \tilde{\Gamma}=\frac{\tilde{t}_u^2+\tilde{t}_b^2}{\Gamma}\,.
\end{equation}

\section{Effective 3-state model}\label{apendiceD}

The inclusion of the dot connected to the edge sites, produces a perturbation of the edge state manifold. If we adjust the dot orbital energy to be zero, we are in a situation where an effective model enables for an analytical treatment of the system, which could describe the near-zero energy physics. To find this model, first we will assume that the edge states, which we denote as $|u\rangle$ for the upper edge and $|b\rangle$ for the lower edge, are well separated from the bulk states, locating inside an energy gap, which is mainly controlled by the ratio of the intracell $t_i$ and intercell $t_e$ hoppings ($|t_i/t_e|$). This condition ensures that edge states do not mix with bulk states, which allows us to write $|u\rangle$ and $|b\rangle$, in the site basis representation as (the $n$ index counts in counterclockwise direction along the ring, starting from the rightmost site)
\begin{align}
    |u\rangle &= \sum_{n=1}^{N_A}\phi^{A}_{n}|A_n\rangle\,,\\
    |b\rangle &= \sum_{n=1}^{N_B}\phi^{B}_{N+1-n}|B_{N+1-n}\rangle\,.
\end{align}

Here, $\phi^{A}_{n}$ and $\phi^{B}_{N+1-n}$ denote the normalizaed wavefunction component of the edge state at the corresponding real space site. This information serves to express the effective Hamiltonian, $H_{\text{eff}}$, in the ($|u\rangle$,$|b\rangle$,$|d\rangle$) basis. The ingredients for $H_{\text{eff}}$ are the onsite energies for each basis state and their mutual interactions. Edge states by the above definition are orthogonal so the only interaction to be included is $H_{d}$. Projecting the real space representation of this interaction into the edge-plus-dot basis, we obtain the following matrix Hamiltonian 
\begin{equation}
    H_{\text{eff}} =
    \begin{pmatrix}
        0             && 0             && \tilde{t}_{u}\\ \\
        0             && 0             && \tilde{t}_{b}\\ \\
        \tilde{t}_{u} && \tilde{t}_{b} && 0
    \end{pmatrix}\,,
\end{equation}
where $\tilde{t}_u=t_u\phi_1^{A}$ and $ \tilde{t}_b=t_b\phi_N^{B}$ are renormalized couplings due to the real-space form of the edge states. This correction is particularly important for short systems, where the terminal sites do not concentrate the majority  of the edge state wavefunction. 

Now, if we diagonalize this Hamiltonian we obtain the following eigenstates 
\begin{align}
    \ket{\psi_0}     &= \frac{-\tilde{t}_b|u\rangle+\tilde{t}_u|b\rangle}{\tilde{t}}\nonumber \\
                     &= -\sin\left(\frac{\theta}{2}\right)\ket{u} + \cos\left(\frac{\theta}{2}\right)\ket{b}\,, \\
    \ket{\psi_{\pm}} &= -\frac{1}{\sqrt{2}} (\frac{\tilde{t}_u|u\rangle+\tilde{t}_b|b\rangle}{\tilde{t}} \pm \ket{d})\nonumber \\
\end{align}
where $\tilde{t}=\sqrt{(\tilde{t}_u^2+\tilde{t}_b^2)}$, $\cos(\theta/2)=\tilde{t}_{u}/\tilde{t}$ and $\sin (\theta/2)=\tilde{t}_{b}/\tilde{t}$. The $\ket{\psi_0}$ state has a zero energy eigenvalue and the $\ket{\psi_{\pm}}$ states have energy eigenvalues $E_{\pm} = \pm \tilde{t}$, respectively. From the analysis of the eigenbasis, we can identify some interesting features that will guide how the entire system ring-plus-dot should be managed. In first place, the $\psi_0$ state is completely decoupled from the dot. However, it should be kept in mind that it is the interaction vector $\textbf{t} = (t_u,t_b)$, and thus the dot indirectly, which dictates the form of $\psi_0$. This decoupling effect is responsible for the subsequent formation of the bound state in the continuum. On the other hand, the nonzero eigenstates couple directly to the dot and also have an edge contribution. Interestingly, this edge contribution is the orthogonal complement of the $\psi_0$ state. Denoting it as $\psi_{\perp}$ we define 
\begin{equation}
    \ket{\psi_{\perp}} = \cos{(\theta/2)} \ket{u}+\sin{(\theta/2)}\ket{b} , 
\end{equation}
such that 
\begin{equation}
    \braket{\psi_0 | \psi_{\perp}} = 0.
\end{equation}

In this way, the dot interaction gives rise to a rotation of the edge state basis, which is entirely described by $\textbf{t}$. This is the key basic ingredient from which we will build the topological characterization of the entire system. More in detail, if we focus in the outcome of the coupling with the dot, this process destroys the degeneracy of the original edge states leaving one zero mode. What remains to be elucidated about this state is if it is still a topologically protected state. In what follows we will argue that the dot-induced decoupled state $\psi_0$ is a topological edge state, which is protected by an emergent (chiral) subsymmetry, which is intimately related to the rotation identified above.

\section{Subsymmetry-protected decoupled edge state}\label{apendiceE}

To show that the surviving zero mode $\psi_0$ retains topological protection, we must study in detail the symmetry landscape of the complete ring-plus-dot system. To start, as it is well known \cite{cayssol2021topological,kuno2019phase,ryu2010topological}, the isolated SSH ring we use in the model corresponds to a standard finite SSH chain, which belongs to the BDI Altland-Zirnbauer classification \cite{Altland1997,schnyder2008classification}. The symmetries in this class are time-reversal symmetry, chiral symmetry, and particle-hole symmetry. Two of these three symmetries could be considered independent, the third being the product of the other two. For the SSH chain, it is chiral symmetry that protects zero-mode edge states that are used in our system, so we only discuss its role hereafter. The fate of this chiral symmetry in the presence of the dot could be inferred straightforwardly to be broken. However, the coupling forbids only a global chiral symmetry, which still leaves room for a less restrictive type of symmetry, the so-called subspace symmetries. To explore that possibility, we must analyze the complete Hamiltonian of the system, since topological protection coming from internal symmetries (such as chiral symmetry) is a property of the whole system. The subspace symmetry that we are interested in follows this same rule. Thus, we must evaluate if the complete Hamiltonian has some invariant subspace. Yet, carrying out the analysis using the real-space (site) basis is highly impractical since the coupling hinders a clear definition of the chiral operators. Here is where our previous survey of the effective edge Hamiltonian becomes crucial. This is because the dot-induced edge rotation, described by the orthogonal matrix 
\begin{equation}
    U =
    \begin{pmatrix}
        \cos{(\theta/2)}  && \sin{(\theta/2)} \\ \\
        -\sin{(\theta/2)} && \cos{(\theta/2)}
    \end{pmatrix}\,,
\end{equation}
is implicitly a transformation that extends across the whole ring \footnote{In this analysis, which involves the whole ring we use the bare hopping amplitudes, not the renormalized ones.}.

This could be understood by recalling that $\psi_0$ (and also $\psi_{\perp}$) is a linear combination of the edge states and these states are in turn defined as a linear combination of a set of real space sites. This naturally leads to define a symmetry-adapted basis for the Hilbert space.

\begin{figure}[ht]
   \includegraphics[width=\columnwidth]{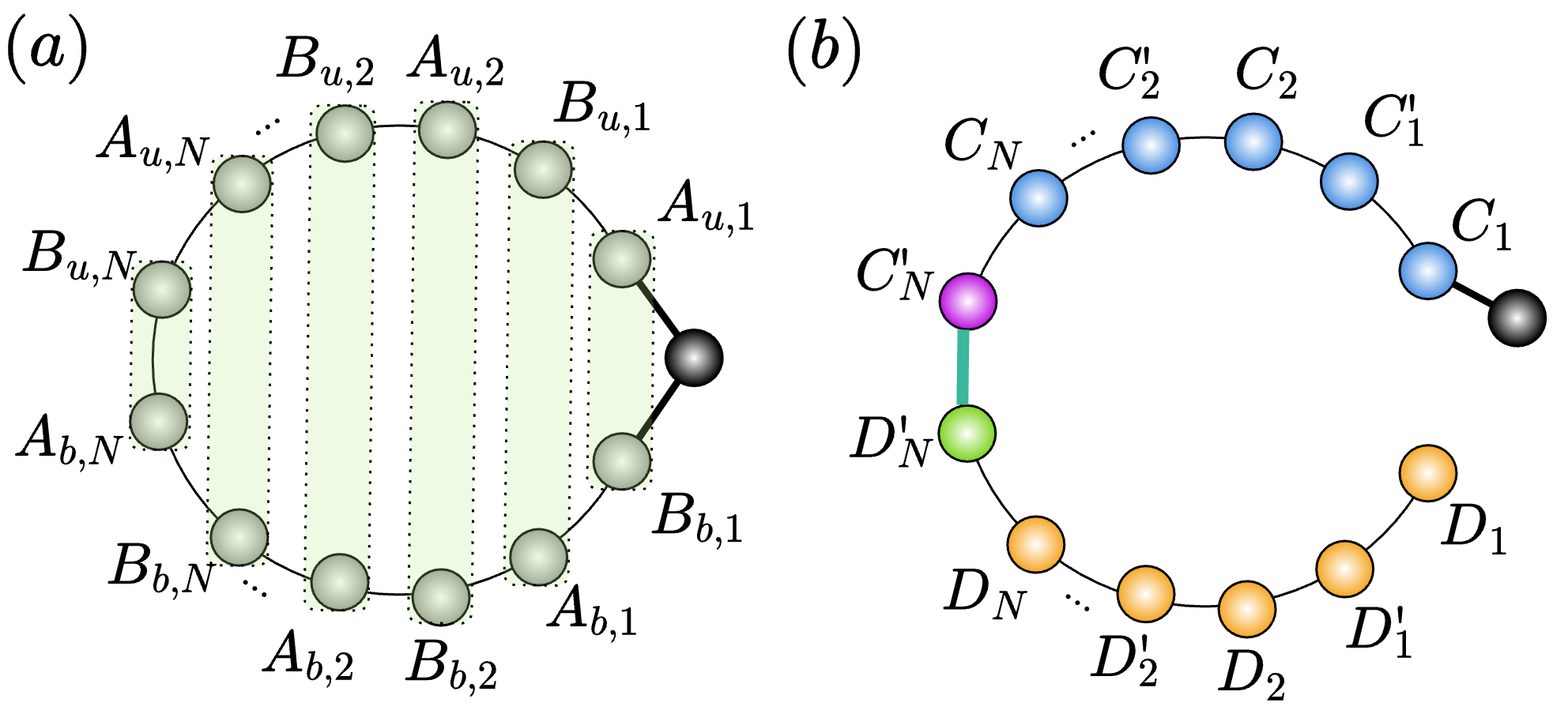}
    \caption{(a) Relabeling of the ring site into two connected chains. The light green rectangles comprise the pairings that will form each change of basis. (b) Diagrammatic form of the ring after the basis transformation representing the effective chains and the effective coupling to the dot. The green and purple sites represent a different onsite energy. Also, the light blue hopping represents a renormalized hopping with respect to the original $t_i$ and $t_e$.}
    \label{FIG_basis_transf}
\end{figure}

To make the basis transformation more transparent we will use a new site labeling, which allows for a more compact index notation. The tagging considers that, for future convenience, the ring is divided into two sectors, the upper half and lower half of the ring, which we call the up sector and bottom sector in what follows. Both halves contain the same number of $N$ sites. To identify the sectors we add a subscript to every original A/B site. Finally, we introduce a common index to count the sites within each sector, such that the count starts at the edge sites at the right of the ring and go to the left, finishing on site $B_{u,N}$ for the up sector and on site $A_{b,N}$ for the bottom sector. This modified labeling has the advantage of using the index value to indicate which are the states that will be mixed to form the new basis. The pairing process is pictorially represented in FIG.\ref{FIG_basis_transf}a. 

As can be observed, there will be two types of pairings. Namely, $(A_{u,n},B_{b,n})$ and $(B_{u,n},A_{b,n})$. We denote the resulting transformed basis states (and also their associated destruction operators) as follows. For $(A_{u,n},B_{b,n})$ we will define $(C_{n},D_{n})$ and for $(B_{u,n},A_{b,n})$ we chose $(C'_{n},D'_{n})$. If we additionally introduce a compact vector notation such that $X_1 = (A_{u,n},B_{b,n})^T$, $X_2 = (B_{u,n},A_{b,n})^T$, $Y_1 = (C_{n},D_{n})^T$ and $Y_2 = (C'_{n},D'_{n})^T$ the sites transformations can be succinctly formulated as
\begin{equation}
    Y_j = U X_j\,, \quad j=\{1,2\}.
\end{equation}
Using the inverse transformations and inserting them into the real space representation of the Hamiltonian, it can be demonstrated (see the SM for the details) that the interaction-adapted representation of the Hamiltonian will be 
\begin{equation}\label{H_CD}
    H = H_C + H_D + H_L + H_d\,,
\end{equation}
where
\begin{align*}
    H_C & = t_1\sum_{n=1}^{N}C^{\dagger}_nC'_n + t_2\sum_{n=1}^{N-1}C_{n+1}C'_{n} + \text{h.c.}\,, \\
    H_D & = t_1\sum_{n=1}^{N}D^{\dagger}_nD'_n + t_2\sum_{n=1}^{N-1}D_{n+1}D'_{n} + \text{h.c.}\,,  \\
    H_L & = \varepsilon'(C'^{\dagger}_NC'_N-D'^{\dagger}_ND'_N) + \xi C'^{\dagger}_ND'_N + \text{h.c.}\,,  \\
    H_d & = gd^{\dagger}C_1 + \text{h.c.}\,. 
\end{align*}
Inspection of this Hamiltonian show special features that are important for the symmetry analysis. First, as expected, the coupling Hamiltonian $H_d$ shows now only a coupling to the effective $C_1$ site. In second place, also something that could be anticipated, most pairings produce two effective SSH chains, a $C-C'$ and a $D-D'$ chain. However, the nontrivial rotation leaves a novel effect with respect to the real space case. 
This is related to the transformation of the hopping amplitude that links both sectors of the ring; the $B^{\dagger}_{u,N}A_{B,N}$ process. The transformation of this term gives the term $H_L$ in the Eq.~(\ref{H_CD}).

If we go through each component of $H_L$ we find two consequences for the effective chains. On one side the operator $\varepsilon_{D'}(C'_NC'_N+D'_ND'_N)$ produces a renormalization of the left end of both chains (differing only in sign). The remaining term, $\xi C'^{\dagger}_ND'_N$, produces a link between the two effective chains with a renormalized hopping amplitude. We graphically summarize the properties of the transformed system in FIG.\ref{FIG_basis_transf}b. Thus, the role of $H_L$ is to get rid of the, in principle possible, left edge states of the effective chains.

Now, that we have a complete characterization of the structure of the model, symmetries could be explored. The key observation is that we have four effective sublattices, $C_n,C'_n,D_n,D'_n$, and their mutual connectivity vary. The critical facts are that, the dot is now only connected to the $C_n$ sublattice and the connection between the effective chains is only through the $C'_n,D'_n$ sublattices. Therefore, If we consider the $D-D'$ chain as a closed system, the $D_n$ sublattice is completely decoupled to \textit{external} agents. This is the cornerstone of the surviving protection mechanism. Despite the system as a whole does not have a chiral symmetry, the $D_n$ subsystem still preserves its own chiral subspace. Following the standard practice in the literature \cite{wang2023sub,kang2024subsymmetry,wang2024construction}, this is a subsymmetry protection. We can formulate this in terms of a block matrix representation to show explicitly the disconnected character of $D_n$. To do this, let us categorize the Hilbert space into three sectors. We use a vector notation to express these sectors. That is, we define the perturbation sector $\Psi_p = (d,C_1,...,C_N,C'_1,...,C'_N)$, the $D'$ sector $\Psi_D = (D_1,...,D_N)$ and the $D'$ sector $\Psi_{D'} = (D'_1,...,D'_N)$. Gathering all three objects into a complete basis vector $\Psi$, with the ordering $\Psi = (\Psi_p,\Psi_{D'},\Psi_{D})$ the block matrix form will be expressed as
\begin{equation}
    H =
    \begin{pmatrix}
        \textbf{H}_p         && \textbf{W}           && 0\\ \\
        \textbf{W}^{\dagger} && \textbf{V}           && \textbf{T}\\ \\
        0                    && \textbf{T}^{\dagger} && 0
    \end{pmatrix}.
\end{equation}
Here, $\textbf{H}_p$ is $(2N+1)\times (2N+1)$ matrix that comprises the whole $C-C'$ chain including the dot coupling to the right edge. $\textbf{W}$ is a $(2N+1)\times N$ matrix that represents the interchain link such that $\textbf{W}=\xi\delta_{2N+1,N}$. $\textbf{V}$ is a $N \times N$ matrix and has only one nonzero entry, which represents the onsite correction to the leftmost site of the $D'$ chain, that is, $\textbf{W}=\varepsilon_{D'}\delta_{N,N}$. Finally, $\textbf{T}$ is a $N \times N$ matrix that contains the intracell and intercell couplings of the $D-D'$ chain, formulated as $\textbf{T} = t_i\delta_{i,j}+t_e\delta_{i,j+1}$. 

This form for $H$ clearly shows that the $D$ block is completely decoupled from the perturbation block. In addition, following reference \cite{wang2023sub}, we could define the projector of the effective sublattice $D$, $P_D$,  as the matrix 
\begin{equation}
    P_D =
    \begin{pmatrix}
        0 && 0 && 0\\ \\
        0 && 0 && 0\\ \\
        0 && 0 && \textbf{I}_N
    \end{pmatrix}\,.
\end{equation}
where $\textbf{I}_N$ is a $N \times N$ unit matrix. This projector has the property that for our system
\begin{equation}
    P_DHP_D = 0.
\end{equation}
This clearly indicates that the $D$ sector has a chiral subsymmetry. In consequence, the above-described mechanism ensures that the edge state associated with this effective sublattice is a topologically protected zero mode of the system. 

\end{document}